\documentclass[conference]{IEEEtran}
\IEEEoverridecommandlockouts

\usepackage{cite}
\usepackage{amsmath,amssymb}
\usepackage{graphicx}
\usepackage{booktabs}
\usepackage{url}
\usepackage{xcolor}

\graphicspath{{figures/}}

\newcommand{\todo}[1]{}

\newcommand{\authorcol}[1]{\makebox[0.3\textwidth]{#1}}
\makeatletter
\newcommand{\linebreakand}{%
  \end{@IEEEauthorhalign}
  \hfill\mbox{}\par
  \mbox{}\hfill\begin{@IEEEauthorhalign}
}
\makeatother

\begin{document}

\title{LiSC: Lesion-Size-Stratified Compression Analysis\\
Shows Small Lesions Vanish While Dice Stays Flat\\
in White Matter Hyperintensity Segmentation}

% 저자 정보를 채우세요.
\author{\IEEEauthorblockN{Junsu Lim}
\IEEEauthorblockA{\authorcol{\textit{OUTTA}}\\
junsu.lim@outta.ai}
\and
\IEEEauthorblockN{Kyeonghun Kim}
\IEEEauthorblockA{\authorcol{\textit{OUTTA}}\\
kyeonghun.kim@outta.ai}
\and
\IEEEauthorblockN{Jiwon Park}
\IEEEauthorblockA{\authorcol{\textit{Sangmyung University}}\\
202421322@sangmyung.kr}
\linebreakand
\IEEEauthorblockN{Sewon Park}
\IEEEauthorblockA{\authorcol{\textit{Sungkyunkwan University}}\\
lia0723@g.skku.edu}
\and
\IEEEauthorblockN{Youngung Han}
\IEEEauthorblockA{\authorcol{\textit{Seoul National University}}\\
yuhan@snu.ac.kr}
\and
\IEEEauthorblockN{Eunseob Choi}
\IEEEauthorblockA{\authorcol{\textit{GIST}}\\
eunseobchoi@gm.gist.ac.kr}
\linebreakand
\IEEEauthorblockN{Ken Ying-Kai Liao}
\IEEEauthorblockA{\authorcol{\textit{NVIDIA AI Technology Center}}\\
kenyingkail@nvidia.com}
\and
\IEEEauthorblockN{Hyuk-Jae Lee}
\IEEEauthorblockA{\authorcol{\textit{Seoul National University}}\\
hyukjae@snu.ac.kr}
\and
\IEEEauthorblockN{Nam-Joon Kim\smash{\textsuperscript{\dag}}}
\IEEEauthorblockA{\authorcol{\textit{Seoul National University}}\\
knj01@snu.ac.kr}
}

\maketitle
% Short rule above the corresponding-author footnote (the paper's only footnote).
\renewcommand{\footnoterule}{\kern-3pt\hrule width 0.4\columnwidth height 0.4pt\kern 2.6pt}
{\let\thefootnote\relax\footnotetext{\textsuperscript{\dag}Corresponding author.}}

% =====================================================================
\begin{abstract}
Deploying white matter hyperintensity (WMH) segmentation on machines
without GPUs motivates model compression. When a 1.98\,M-parameter U-Net
is reduced to 0.12\,M parameters, the Dice similarity coefficient (DSC)
falls by only 0.016, but
small-lesion recall falls by 0.197, showing that DSC hides a much larger
loss. We compare four compression families and an attention variant at a
matched parameter budget using lesion-size-stratified recall. Removing
the deepest U-Net stage gives the highest small-lesion recall (0.479) of the
compression families, not significantly different from a four-times-larger
model, with DSC close to the uncompressed baseline. This gain costs 3.4
times the MACs of uniform width scaling; at matched compute (and one quarter
of the parameters), the recall gain is offset by lower lesion precision. Compression studies for WMH segmentation
should therefore report lesion-size-stratified recall alongside DSC.
% 아래 다섯 문장을 영어로 풀면 됩니다.
%  (1) WMH 분할 모델을 GPU 없는 환경에 배포하려면 압축이 필요하다.
%  (2) 그런데 1/16로 줄이면 DSC는 0.010만 떨어지는 반면
%      작은 병변 재현율은 0.201 떨어진다. DSC가 이 손실을 숨긴다.
%  (3) 네 압축 계열과 어텐션을 같은 0.12M 파라미터에서
%      병변 크기별 재현율로 비교했다.
%  (4) 가장 깊은 단계를 제거한 구조가 0.479로 가장 좋았고,
%      4배 큰 모델과 같은 수준이며 DSC는 원본 수준을 유지했다.
%  (5) 경량화 연구는 DSC만 보고해서는 안 된다.
\end{abstract}


% =====================================================================
\section{Introduction}

% 1문단: WMH가 무엇이고 왜 자동 분할이 필요한가.
%        치매·뇌졸중 위험 평가에 쓰이는 지표다.
White matter hyperintensities (WMH) are visible lesions on brain MRI and
are used as imaging markers in dementia and stroke risk assessment.
Manual delineation is time-consuming and variable, so automatic
segmentation is needed for consistent quantification.

% 2문단: 배포 제약. 상위권 방법은 GPU 서버의 앙상블이다.
%        병원 판독실 PC에는 GPU가 없고 영상을 외부로 보내기
%        어려운 경우가 있어 압축 연구가 늘고 있다.
High-performing segmentation systems often rely on ensembles or large
models that assume GPU-side inference. In routine reading rooms, however,
GPU hardware may be unavailable, and sending scans outside the hospital
can be difficult; this motivates compact models for local deployment
\cite{zhu2022vbnet,mahe2026strokeseg,lan2026kd}. The same constraint
applies to CPU-only edge hardware such as scanner-side or portable
workstations, for which we use single-thread CPU latency and memory as a
conservative proxy.

% 3문단 — 문제 제기. 여기가 논문의 핵심입니다.
%        기존 압축 연구는 결과를 DSC 하나로 보고한다.
%        그러나 DSC는 겹친 픽셀 수로 점수를 매기므로 큰 병변이 지배한다.
%        이 데이터에서 작은 병변은 개수로 전체의 37%지만 부피로는 2% 미만이다.
%        실제로 파라미터를 1/16로 줄였을 때 DSC는 0.010만 떨어졌지만
%        작은 병변 재현율은 0.201 떨어졌다. 스무 배 차이다.
The usual summary metric for compression is the Dice similarity
coefficient (DSC), but DSC is dominated by
overlapping pixels and therefore by large lesions. In our test set, small
lesions are 36\% of lesions by count but under 1\% by volume. When the
baseline is reduced from 1.98\,M to 0.12\,M parameters, DSC drops by only
0.016, while small-lesion recall drops by 0.197, a change about 12 times
larger (three-seed mean of the compressed model).

% 4문단 — 연구 질문.
%        그렇다면 같은 파라미터 수로 줄일 때
%        어떤 압축 방식이 작은 병변을 가장 덜 잃는가?
This raises the question studied here: at a matched parameter budget,
which compression strategy loses the fewest small lesions?

The contributions of this paper are threefold:
\begin{itemize}
  \item We show that compression removes small lesions in a way DSC does
        not reveal, by measuring recall stratified by lesion volume.
  \item We compare four compression families and an attention variant
        under a \emph{matched parameter budget} on the same model and data.
  \item For this U-Net family and dataset, we derive a guideline---remove
        the deepest stage, keep channels at high resolution---together
        with its compute cost, which we report rather than hide.
\end{itemize}

% =====================================================================
\section{Related Work}

Compact WMH segmentation has been studied before; for example, VB-Net
reduces the model to 1.08\,M parameters, but does not analyze compression
against an uncompressed counterpart or stratify performance by lesion
size \cite{zhu2022vbnet}. Compression has also been studied for related
segmentation tasks: StrokeSeg2 uses distillation to preserve lesion F1,
and Lan et al. combine $1/4$ channel scaling with output distillation
\cite{mahe2026strokeseg,lan2026kd}. These settings differ from small WMH
segmentation because larger stroke lesions or anatomical structures are
less likely to vanish at coarse resolution. Depth reduction and shallow
U-Net variants are also known \cite{zhou2020unetpp}. Missed
small deep WMH have further been addressed with post-hoc uncertainty
estimation \cite{philps2025}. Our contribution is not to claim these
ideas as new, but to quantify, at a matched parameter budget, which
compression family preserves small lesions best.

% =====================================================================
\section{Method}

\subsection{Data and Lesion Definition}

We use the MICCAI WMH Segmentation Challenge dataset \cite{kuijf2019wmh}:
170 subjects from three institutions and five scanners, with the
organizers' split of 60 training and 110 test subjects. Two scanners
appear only in the test set. We use FLAIR alone as input.

A lesion is one 26-connected component of the ground-truth mask after
removing label 2 (other pathology). The test set contains 6{,}939
lesions. Volume thresholds were fixed \emph{before} any test result was
examined, by splitting the 3{,}680 training lesions into volume tertiles:
small $<11.0\,\mathrm{mm^3}$, medium $11.0$--$28.1\,\mathrm{mm^3}$, large
$\geq 28.1\,\mathrm{mm^3}$. Small lesions make up 2{,}499 of the test
lesions (36\%). The threshold is defined by volume rather than voxel
count because voxel size varies across scanners: the same
$11\,\mathrm{mm^3}$ spans 2.3 voxels on one scanner and 6.3 on another.

\subsection{Baseline and Matched Parameter Budget}

The baseline is a 2.5D U-Net \cite{ronneberger2015unet} (MONAI \texttt{BasicUNet}) with five stages
and channels 32--32--64--128--256, giving 1.98\,M parameters and 4.98\,G
MACs per $256\!\times\!256$ slice. The input stacks the slice above, the
current slice and the slice below as three channels.
% 2.5D를 쓴 이유: 슬라이스가 3mm로 두꺼워 3D 합성곱의 이득이 작고,
% 파라미터·메모리 증가가 경량화 목적과 맞지 않는다.
We use 2.5D rather than 3D because slices are 3\,mm thick, limiting the
benefit of through-plane convolution, while 3D models increase parameters
and memory in conflict with the compression goal.

% 학습 설정: 60 epoch, AdamW (lr 1e-3, wd 1e-4), cosine, BCE+Dice,
% 라벨 2 제외, 병변 슬라이스 3배 샘플링, 검증 9명 DSC 최대 epoch 선택.
Models are trained for 60 epochs with AdamW (learning rate $10^{-3}$,
weight decay $10^{-4}$), a cosine schedule, and BCE+Dice loss after
excluding label 2. Lesion-containing slices are sampled three times more
often, and the checkpoint is selected by the best DSC on the nine-subject
validation split.

Every compressed model is held to the same parameter count, about
0.11--0.14\,M (W0.25: 0.125\,M; depth-reduced: 0.130\,M), one sixteenth
of the baseline. If models differ in size the
larger one wins by default and the question ``which method loses less''
cannot be asked. At a fixed budget, any difference reflects \emph{where}
the parameters were spent. Parameter count alone is not a fair cost
measure: convolution parameters scale with the square of the channel
count and are independent of spatial size, while MACs scale with channels
squared \emph{times} spatial size. We therefore report MACs and measured
CPU time alongside.

\subsection{Compression Families}

\begin{itemize}
  \item \textbf{Structural, width.} All channels scaled to $1/4$ (W0.25;
        8 channels at the first stage).
  \item \textbf{Structural, depth.} The deepest stage is removed and the
        remaining stages widened to 16 channels at the first stage.
  \item \textbf{Pruning.} L1-norm filter pruning \cite{li2017pruning},
        staged $32\!\to\!24\!\to\!16\!\to\!8$ with retraining at each step.
  \item \textbf{Quantization.} Post-training INT8 (ONNX QDQ), 256
        calibration slices, per-channel MinMax, no retraining.
  \item \textbf{Distillation.} Teacher W1.0 to student, logit
        distillation at $\tau=2$ \cite{hinton2015distilling}; both the BCE
        and distillation terms use a per-lesion weight
        $\sqrt{V_{\mathrm{med}}/V}$ clipped to $[1,4]$.
  \item \textbf{Attention gates.} Attention U-Net gates
        \cite{oktay2018attention} on every skip connection
        ($+3.5\%$ parameters).
\end{itemize}

Pruning, quantization and distillation operate on an existing model,
whereas structural changes and attention alter the design itself. We do
not combine two changes at once, since the contribution of each could not
then be separated.

\subsection{Evaluation}

Predictions are mapped back to the original resolution and scored with
the official challenge definitions. The operating threshold is fixed at
0.5 for every model. We report DSC, absolute volume difference (AVD), lesion
F1, and recall stratified by lesion size. After predictions inside label-2
regions are removed, a ground-truth lesion is detected if any predicted voxel
overlaps it, and a predicted 26-connected component is a true positive if it
overlaps any lesion; a lesion split into several components is thus counted
once, and a component spanning several lesions detects each. Recall cannot be read
alone---a model that paints the entire image attains recall 1.0---so
every claimed recall gain is checked against AVD, lesion precision, and
lesion F1, which fall when extra detections are false positives.
Differences between models are tested with a subject-level paired
bootstrap: per-subject metrics are averaged over seeds, and the 110 test
subjects are resampled 10{,}000 times.
Core models use three seeds; models marked $^{*}$ use one and are
reported for reference only, never as the basis of a ranking or
conclusion. The uncompressed W1.0 baseline and the INT8 conversions in
Table~\ref{tab:hidden} also have a single seed and serve only as
reference points for the size of the loss.

% =====================================================================
\section{Results}

\subsection{Compression Removes Small Lesions Invisibly to DSC}

\begin{table}[t]
\caption{Compression degrades small lesions far more than DSC suggests
(seed 0, original resolution, 110 test subjects).}
\label{tab:hidden}
\centering
\footnotesize
\begin{tabular}{lcccc}
\toprule
Model & Size & DSC & \multicolumn{2}{c}{Lesion recall} \\
\cmidrule(lr){4-5}
      &      &     & Small & Large \\
\midrule
W1.0 FP32 (1.98\,M)  & 7.94\,MB & 0.766 & 0.563 & 0.955 \\
W1.0 INT8            & 2.13\,MB & 0.757 & 0.462 & 0.935 \\
W0.5 FP32 (0.50\,M)  & 2.01\,MB & 0.758 & 0.467 & 0.926 \\
W0.25 FP32 (0.12\,M) & 0.53\,MB & 0.756 & 0.362 & 0.904 \\
W0.25 INT8           & 0.25\,MB & 0.735 & 0.268 & 0.873 \\
\midrule
$\Delta$ W1.0$\to$W0.25 & & $-0.010$ & $\mathbf{-0.201}$ & $-0.051$ \\
\bottomrule
\end{tabular}
\end{table}

% 설명 2~3문장: DSC 0.010 vs 작은 병변 0.201, 스무 배 차이.
% 큰 병변은 0.051. 구조와 파라미터가 같은 INT8 변환만으로도 0.101이
% 떨어지므로 "작아서 당연하다"로 설명되지 않는다.
% 왜 DSC가 못 보는가: 작은 병변은 개수로 37%지만 픽셀로는 2% 미만이다.
Table~\ref{tab:hidden} shows the failure mode that DSC hides. In this
seed-0 comparison, reducing the baseline from 1.98\,M to 0.12\,M parameters
lowers DSC by only 0.010 but small-lesion recall by 0.201, while large
lesion recall falls by 0.051; averaged over three W0.25 seeds the drops
are 0.016 and 0.197. The loss is not explained by reduced capacity alone:
INT8 conversion of the three-seed W0.25 models, which leaves architecture
and parameter count unchanged, lowers small-lesion recall from
$0.366 \pm 0.011$ to $0.292 \pm 0.042$.

\begin{figure}[t]
\centering
\includegraphics[width=\columnwidth]{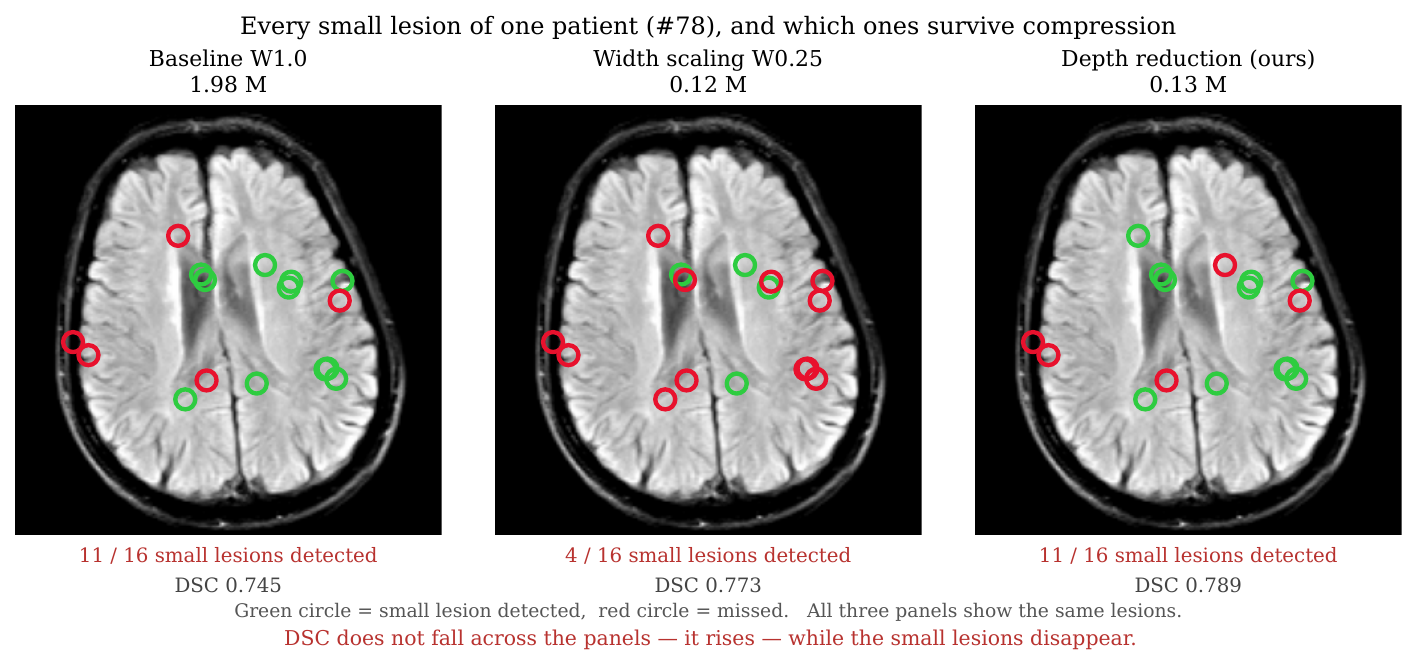}
\caption{Every small lesion of one test subject (\#78), chosen for
illustration; its 16 small lesions are close to the test-set median of
17. Green: detected; red: missed. All three panels show the same 16
lesions. Detection falls from 11 to 4 and recovers to 11, while DSC
\emph{rises} across the panels (0.745, 0.773, 0.789); over the whole test
set, DSC instead falls slightly with compression (Table~\ref{tab:hidden}).}
\label{fig:map}
\end{figure}

% 설명 2문장: 압축 모델은 애매한 픽셀을 칠하지 않는 보수적 방향으로
% 움직이는데, 큰 병변의 흐릿한 경계에서 과잉 칠이 줄어 DSC가 오히려 오른다.
% 작은 병변은 전체가 애매한 픽셀이라 통째로 사라진다.
Fig.~\ref{fig:map} illustrates why the two metrics can move in opposite
directions. A conservative model can gain DSC by reducing over-painting
along uncertain large-lesion boundaries, while a small lesion may consist
almost entirely of such uncertain pixels and disappear as a whole.

\subsection{Matched-Budget Comparison}

\begin{table*}[t]
\caption{Compression families and an attention variant at a matched
parameter budget ($\approx$0.11--0.14\,M; INT8 in Table~\ref{tab:hidden}). Original-resolution official evaluation, 110 test
subjects. Rows below the second rule are references outside the matched
budget. Lesion P: lesion-level precision. Bold: recommended configuration. $^{*}$Single seed, reference only.}
\label{tab:main}
\centering
\footnotesize
\setlength{\tabcolsep}{4pt}
\begin{tabular}{llcccccccc}
\toprule
Family & Method & Seeds & MACs & Size & DSC & AVD & Lesion P & Lesion F1 & Small-lesion recall \\
\midrule
Baseline & W1.0 (1.98\,M)$^{*}$ & 1 & 4.98\,G & 7.94\,MB & 0.766 & 24.6\% & 0.653 & 0.679 & 0.563 \\
\midrule
Structural & Width scaling W0.25 & 3 & 0.32\,G & 0.53\,MB & 0.750 & 25.2\% & 0.658 & 0.609 & $0.366 \pm 0.011$ \\
Structural & Decoder simplification$^{*}$ & 1 & 0.26\,G & 0.47\,MB & 0.747 & 22.9\% & 0.678 & 0.619 & 0.367 \\
Structural & Two deepest stages removed$^{*}$ & 1 & 2.93\,G & 0.52\,MB & 0.766 & 21.0\% & 0.765 & 0.697 & 0.451 \\
\textbf{Structural} & \textbf{Deepest stage removed} & 3 & 1.08\,G & 0.54\,MB & 0.765 & 22.8\% & 0.676 & 0.667 & $0.479 \pm 0.009$ \\
Pruning & L1 filter pruning & 3 & 0.32\,G & 0.53\,MB & 0.743 & 22.4\% & 0.643 & 0.621 & $0.397 \pm 0.005$ \\
Distillation & Size-aware KD & 3 & 0.32\,G & 0.53\,MB & 0.743 & 33.3\% & 0.632 & 0.616 & $0.420 \pm 0.007$ \\
Distillation & Pruning + KD$^{*}$ & 1 & 0.32\,G & 0.53\,MB & 0.754 & 22.6\% & 0.692 & 0.644 & 0.400 \\
Distillation & Depth reduction + KD & 3 & 1.08\,G & 0.54\,MB & 0.761 & 27.6\% & 0.698 & 0.675 & $0.466 \pm 0.040$ \\
Attention & Depth reduction + attention gates & 3 & 1.10\,G & 0.56\,MB & 0.763 & 23.3\% & 0.660 & 0.664 & $0.501 \pm 0.011$ \\
\midrule
Reference & Depth removed, compute-matched (0.03\,M) & 3 & 0.28\,G & 0.15\,MB & 0.740 & 28.7\% & 0.630 & 0.609 & $0.418 \pm 0.033$ \\
Reference & Width scaling W0.5 (0.50\,M) & 3 & 1.26\,G & 2.01\,MB & 0.762 & 23.1\% & 0.672 & 0.662 & $0.470 \pm 0.003$ \\
\bottomrule
\end{tabular}
\end{table*}

\begin{figure*}[!t]
\centering
\includegraphics[width=\textwidth]{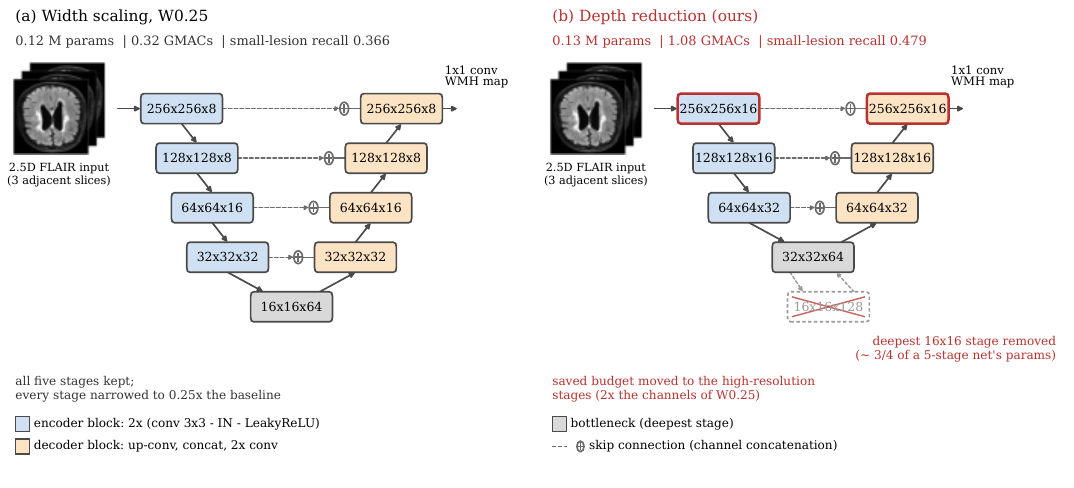}
\caption{Two networks at a matched parameter count (0.125\,M and 0.130\,M). Left:
uniform width scaling (W0.25). Right: the deepest stage removed and the
remaining stages widened. The first stage, where small lesions are still
visible, carries 8 versus 16 channels.}
\label{fig:arch}
\end{figure*}

% 설명 3~4문장: 우선순위는 깊이 > 증류 > 프루닝 > 채널 폭.
% 채널 폭 축소 대비 +11.3%p, 원본 대비 잃었던 작은 병변의 약 57%를 되찾았다.
% DSC는 원본 수준(0.765 vs 0.766)이고 AVD는 원본보다 작으므로
% 더 칠해서 더 찾은 것이 아니다.
Among the three-seed compression families in Table~\ref{tab:main},
removing the deepest stage gives the highest small-lesion recall, followed
by size-aware distillation, L1 filter pruning, and uniform width scaling;
adding attention gates gives an inconclusive recall change at a cost in
lesion precision (Sec.~\ref{sec:tricks}). It
is 11.3 percentage points above width scaling (0.479 vs. 0.366), a
comparison between three-seed models. Relative to the single-seed
baseline (reference only), this corresponds to recovering about 57\% of
the small-lesion loss, with DSC close to the baseline value (0.765 vs.
0.766); part of this recovery is bought with extra compute
(Sec.~\ref{sec:compute}). Across the 110 test subjects, depth reduction exceeds width scaling by
0.113 small-lesion recall (95\% CI 0.095--0.131; higher in 94 subjects)
while also raising lesion precision ($+0.018$, CI 0.003--0.032) and
lesion F1 ($+0.057$, CI 0.048--0.066) and lowering AVD ($-2.5$ points,
CI $-4.7$ to $-0.5$). The additional detections are therefore not bought
with additional false-positive lesions. The recall gain over width scaling
holds on all five scanners ($+0.03$ to $+0.15$), including the two seen only
at test time ($+0.13$ and $+0.03$). Its recall advantage over pruning
($+0.082$, CI 0.063--0.100) and distillation ($+0.059$, CI 0.042--0.076)
is likewise accompanied by higher lesion precision.

% 채널 폭 축소를 비교군으로 삼은 이유 1문장:
% 증류의 학생 구조도 프루닝의 결과물도 결국 폭이 줄어든 U-Net이므로,
% 폭 축소는 다른 세 계열이 공통으로 깔고 있는 바탕 구조다.
Removing the two deepest stages (single seed, reference only) reaches the
highest lesion precision (0.765) and F1 (0.697) in Table~\ref{tab:main}, but
its lower small-lesion recall (0.451) and 2.93\,GMACs, 2.7 times the
one-stage variant, make it unattractive under a compute budget.

Width scaling is the relevant control because the student used for
distillation and the model produced by pruning are both, in effect,
U-Nets with reduced channel capacity.

\subsection{Why the Deepest Stage Can Go}

% 기전 3문장: U-Net은 단계마다 영상을 절반으로 줄인다
% (256 -> 128 -> 64 -> 32 -> 16). 3복셀 병변은 16x16에서 0.2복셀이 되어
% 이미 없다. 즉 가장 깊은 단계는 작은 병변에 대한 정보를 갖고 있지 않은데,
% 파라미터는 그곳이 전체의 약 1/3이다.
Fig.~\ref{fig:arch} shows how the two matched-budget structures differ.
The mechanism is consistent with the U-Net resolution schedule. Each
downsampling stage halves the image size (256, 128, 64, 32, and
16 pixels), so a lesion three pixels across spans only about 0.2 pixel
at the $16\!\times\!16$ stage. The deepest stage therefore has little spatial
evidence for small lesions, yet its encoder and decoder blocks hold about three quarters (74\%) of
the parameters.

% 블록 민감도 1문장: 원본에서 블록 하나씩 필터 절반을 잘라 DSC 변화를
% 재면, 가장 깊은 층은 656k를 잘라도 -0.002인 반면
% 가장 얕은 층은 20k만 잘라도 -0.11이다.
A block-sensitivity check on the baseline supports the same interpretation:
halving filters in the deepest encoder block removes 656k parameters but
changes DSC by only 0.002 (deepest decoder block: $-0.038$), whereas
halving filters in the shallowest block removes
about 17k parameters and reduces DSC by 0.11.

Compared against a model four times larger, depth reduction (0.13\,M,
1.08\,G) reaches $0.479 \pm 0.009$ while W0.5 (0.50\,M, 1.26\,G; Table~\ref{tab:main}) reaches
$0.470 \pm 0.003$---not significantly different, at one quarter the size
and lower compute. The subject-level difference is $+0.008$ (CI $-0.006$
to 0.023), with no difference in lesion precision or F1.
% 1문장: 깊이 축소 모델은 W0.5에서 가장 깊은 단계만 떼어낸 것이므로,
% 이는 그 단계가 파라미터만 차지하고 일을 하지 않았다는 직접 증거다.
Because this model has the architecture of W0.5 without its deepest
stage (trained from scratch), the comparison suggests that this stage
contributes little small-lesion evidence at this scale.

\subsection{Training Tricks Do Not Substitute for Structure}\label{sec:tricks}

% 증류 2문장: 폭 축소 위에서는 0.366 -> 0.420으로 회복하지만
% AVD가 25.2%에서 33.3%로 커진다. 깊이 축소 위에 얹으면
% 0.479 -> 0.466으로 늘지 않고 AVD(27.6%)와 seed 편차(0.040)만 커진다.
% 증류는 구조적 결함을 메우는 기법이므로 구조를 고치면 메울 것이 남지 않는다.
Distillation helps the poorly allocated W0.25 student, increasing
small-lesion recall from 0.366 to 0.420, but at the cost of volume
accuracy: AVD rises from 25.2\% to 33.3\%. When added to the
depth-reduced structure, distillation gives no recall gain (0.479 to
0.466) and increases both AVD (27.6\%) and seed variation (0.040). Thus,
distillation partly compensates for a structural deficit, but it does not
substitute for allocating parameters to the stages where small lesions
remain visible.

% 어텐션 2문장: 사전에 "차이 0.02 미만이면 무승부"로 정해 두었고
% 실제 차이는 0.014였다. 세 seed 모두 재현율이 올랐으나 정밀도가
% 0.642에서 0.631로 떨어져 F1은 그대로다. 파라미터를 3.5% 더 쓰고
% 얻은 것이 없다.
For attention gates, we used a criterion specified before the attention
runs: a difference below 0.02 was treated as a tie, whereas a difference
of at least 0.03 was treated as meaningful. Adding attention gates to the
depth-reduced model (Table~\ref{tab:main}, original-resolution evaluation
as for all other models) changes small-lesion recall from $0.479 \pm 0.009$ to $0.501 \pm 0.011$, a
gap of 0.022 that falls between the two thresholds and is therefore
inconclusive. At the subject level, the recall gain ($+0.023$, CI
0.010--0.036) is matched by a loss of lesion precision ($-0.016$, CI
$-0.027$ to $-0.006$), leaving lesion F1 unchanged ($-0.003$, CI $-0.009$
to 0.003). Attention thus trades precision for recall and adds 3.5\%
parameters without a net benefit.

\subsection{Compute Cost}\label{sec:compute}

% 3문장: 깊이 축소는 파라미터는 같지만 MACs가 폭 축소의 3.4배이고,
% 실측 CPU 시간은 환자당 1.4초에서 4초로 2.8배다. 다만
% (a) 같은 성능의 W0.5보다는 빠르고,
% (b) 계산량까지 맞춘 모델(0.03M, 0.28G)도 0.418로 폭 축소(0.366)를 이긴다.
% 즉 가장 깊은 단계를 빼는 것 자체는 계산량 대가 없이 이득이고,
% 0.418에서 0.479로 더 올리는 부분이 계산량을 지불하고 사는 것이다.
Depth reduction has the same parameter budget as W0.25 but uses 3.4 times
more MACs (1.08\,G vs. 0.32\,G), and the median per-subject CPU time on a
single thread of an Intel Xeon (2.2\,GHz, Google Colab, ONNX Runtime)
increases from 2.2 to 4.0 seconds, with peak inference memory (batches of
16 slices) rising from 0.49 to 1.0\,GB; the uncompressed W1.0 model needs
13.8\,s and 2.0\,GB. We did not fix a target latency or memory budget;
compression matters most when the CPU is shared with other software or is
smaller than this one. Two checks place this cost in context. First, the model is still
cheaper than the performance-matched W0.5 model (1.08 vs. 1.26\,GMACs;
4.0 vs. 5.1\,s). Second, a compute-matched depth-reduced variant
(0.28\,G; three seeds), which also has only one quarter of the parameters
(0.03\,M), raises small-lesion recall over
W0.25 ($0.418 \pm 0.033$ vs. $0.366 \pm 0.011$; $+0.052$, CI 0.037--0.066)
but loses lesion precision ($-0.028$, CI $-0.043$ to $-0.013$), leaving
lesion F1 unchanged. The net improvement of the full depth-reduced model
thus requires its additional computation (and parameters); matching both
at once was not tested.

% =====================================================================
\section{Discussion}

% 1문단 — 함의. 압축할 때 작은 병변을 지키려면 파라미터를 어디에 써야
% 하는가에 대한 답은 "작은 병변이 아직 보이는 고해상도 단계의 채널에
% 써라"이다. 학습 기법이나 추가 기구는 그다음이다.
The practical implication is that, under a tight parameter budget,
compression should spend capacity where small lesions are still spatially
visible. In this U-Net family and dataset, that means keeping channels in the
high-resolution stages and removing the deepest stage, rather than first
shrinking every stage uniformly and relying on training tricks or added
modules to recover the loss.

% 2문단 — 보고 관행. 경량화 연구가 DSC만 보고하면 이 손실이 드러나지
% 않는다. 병변 크기별 재현율을 함께 보고할 것을 제안한다.
The reporting implication is equally important. If lightweight WMH
models are evaluated only by DSC, a model can appear nearly unchanged
while losing many small lesions. We therefore recommend reporting
lesion-size-stratified recall together with DSC, with AVD or lesion
precision used to check that higher recall is not obtained by simply
painting more voxels.

% 3문단 — 한계. 데이터셋 1개, U-Net 계열 1개, FLAIR 단일 입력.
% 임상 결과와의 연관성은 검증하지 않았다. 계열당 대표 기법 하나씩만
% 다루었으며 QAT와 특징 증류는 향후 과제다. 실기기 속도는 CPU 한
% 기종에서만 측정했다.
This study has several limitations. It uses one dataset, one U-Net family,
and FLAIR as the only input sequence, so the guideline should be tested on
other architectures, resolutions, and datasets, and it does not test whether
the additional small lesions change clinical decisions. We evaluate one
representative method per compression family, so the ranking depends on
these implementations; quantization-aware training and feature distillation
remain future work. Depth reduction also widens the first stage to 16
channels, and a five-stage control that widens only the early stages would
be needed to separate the two effects. The baseline that defines the loss
has a single seed. Runtime and memory were measured on one CPU platform,
not on embedded or mobile devices, and energy was not measured. All models use a fixed probability threshold of 0.5,
and threshold-free lesion-level metrics were not computed. In a check
on W0.25 and size-aware distillation, thresholds calibrated per model on
the validation split (0.45--0.90) traded small-lesion recall for lesion
precision while leaving lesion F1 essentially unchanged (0.604 vs. 0.609
for W0.25), and distillation's recall advantage persisted at matched
lesion precision ($+0.043$, higher in 76 of 110 subjects); the
depth-reduced model was not re-thresholded, because per-model threshold
sweeps were only run for these two models. Finally,
checkpoints were selected by validation DSC, the very metric we argue
under-weights small lesions; selecting by small-lesion recall could favor
different epochs.

% =====================================================================
\section{Conclusion}

% 4~5문장: 무엇을 줄이느냐가 결정적이다. 같은 0.12M에서 깊은 단계를 빼고
% 얕은 층을 지킨 구조가 0.479로 폭 축소(0.366), 프루닝(0.397),
% 증류(0.420)를 모두 앞섰고 4배 큰 모델과 동급이며 DSC는 원본 수준을
% 유지했다. 대가는 계산량이며 환자당 약 4초다.
% 경량화 연구는 DSC만 보고해서는 안 된다.
What is removed matters as much as how much is removed. On this dataset, at the same
$\approx$0.12--0.13\,M-parameter budget, removing the deepest stage and preserving
high-resolution channels reaches 0.479 small-lesion recall, above width
scaling (0.366), pruning (0.397), and distillation (0.420). It is not
significantly different from a four-times-larger W0.5 model, with DSC close to
the uncompressed baseline, but the price is higher computation: about 4 seconds
per subject on a single CPU thread. Lightweight WMH segmentation should not be judged by
DSC alone.

\section*{Acknowledgment}
This work was supported by IITP grants funded by MSIT (IITP-2023-RS-2023-00256081 and RS-2026-25549926) and the ANCHOR Program funded by MOE and the Seoul Metropolitan Government (2026-ANCHOR-01-110), Republic of Korea.

% =====================================================================
\bibliographystyle{IEEEtran}
\bibliography{refs}

\end{document}